# Designing cryo-compatible ferroelectric hafnia devices through electrode and interface control

Chaehyeong Ha[a,e], Jeongmin Han[b,e], Jeong Hwan Han[b], Hye Ryeong Lee[a,c], Taehwan Moon[d,*], Yoon Jang Chung[a,*]

[a] Department of Chemical and Biological Engineering, Korea University, Seoul 02841, Republic of Korea

[b] Department of Materials Science and Engineering, Seoul National University of Science and Technology, Seoul 01811, Republic of Korea

[c] Korea Institute of Industrial Technology (KITECH), Cheonan 31056, Republic of Korea

[d] Department of Intelligence Semiconductor Engineering, Ajou University, Suwon 16499, Republic of Korea

[e] *These authors contributed equally to this work*

[*] *Corresponding authors: taehwanm@ajou.ac.kr, yoonjang@korea.ac.kr*

# Abstract

Ferroelectric hafnium zirconium oxide (HZO) is a promising material for next-generation electronic devices due to its excellent scalability and compatibility with complementary metal-oxide-semiconductor processing. As quantum and cryogenic memory applications demand reliable low-temperature performance, the development of stable cryogenic ferroelectrics is becoming increasingly critical. To address this need, we propose a ferroelectric capacitor architecture optimized for cryogenic compatibility. Electrical characterization of asymmetric Pt/HZO/TiN and symmetric Pt/HZO/Pt capacitors show that devices with TiN electrodes experience severe degradation below –125 °C, including asymmetric coercive voltage shifts and collapsed polarization-voltage hysteresis profiles, while Pt/HZO/Pt symmetric devices maintain stable switching down to –175 °C. X-ray photoelectron spectroscopy revealed a $TiO_xN_y$ interlayer at the HZO/TiN interface, absent in Pt devices. This oxidized TiN layer exhibits carrier freeze out at low temperatures, causing the anomalous behavior. Our findings highlight the importance of electrode materials and interface chemistry for achieving reliable cryogenic ferroelectric devices, guiding future strategies to optimize performance for low-temperature environments.

# 1. Introduction

Ferroelectric devices are emerging as versatile candidates for various next-generation electronics, offering non-volatile operation [1-3], analog programmability for neuromorphic computing [3-5], and energy-efficient logic [6-8]. Traditional perovskite oxides, such as $Pb(Zr,Ti)O_3$ and $BaTiO_3$ [9-11] have long played a central role in the development of ferroelectric random-access memory (FeRAM) due to their robust polarization and high Curie temperatures. However, it is challenging to implement the large-scale integration of perovskite ferroelectrics, due to factors such as difficulties in scaling thickness below 100 nm, incompatibility with mainstream complementary metal–oxide–semiconductor (CMOS) processing, the presence of volatile elements like lead, and issues with retention in thin-film geometries [14].

In 2011, the Böscke group discovered ferroelectricity in thin films of $HfO_2$ with a fluorite structure [15], fundamentally transforming the field. Unlike classic perovskites, hafnia-based ferroelectrics rely on local displacements of oxygen vacancies and can stabilize a metastable polar orthorhombic ($Pca2_1$) phase through doping, strain engineering, and electric field cycling. The key advantage of $HfO_2$-based materials is their ability to preserve switchable ferroelectric polarization even at thicknesses below 10 nm [16], overcoming the critical scaling barrier of conventional ferroelectric oxides. Furthermore, their wide bandgap, chemical simplicity, and strong compatibility with advanced deposition technologies such as atomic layer deposition (ALD) have resulted in a surge of research and device innovation over the past decade [17].

Following this breakthrough, various doped derivatives of $HfO_2$ have been studied to stabilize and optimize ferroelectric performance. The stabilization of the polar orthorhombic phase—distinct from the monoclinic ground state of bulk $HfO_2$—is strongly affected by the choice and concentration of dopants, deposition conditions, and strain environment. In particular, hafnium zirconium oxide (HZO) combines excellent scalability with low operating voltage and competitive retention [18,19], positioning it as a leading material for embedded FeRAM [20], emerging non-volatile memories [21], and negative-capacitance field-effect transistors that target sub-thermionic switching [22,23].

While less conventional, another intriguing potential application of HZO ferroelectric devices is in the field of quantum computing. Although superconducting qubits are being highlighted as candidates to revolutionize the world of computing [24-26], it is becoming ever more evident that they cannot achieve this alone. The augmentation of classical memory technology is crucial, and because most quantum computers operate at extremely low temperatures, interest in the development of cryogenic memories is also on the rise [26]. Given the multifaceted utility of HZO-based ferroelectrics, this implies that they can emerge as leading candidates for quantum circuit integration once a baseline of cryogenic operation is properly established [27].

Beyond quantum computing, cryogenic memory research is also driven by the demands of large-scale artificial intelligence (AI) data centers [26,28,29]. Operating computing hardware at cryogenic temperatures reduces thermal noise and voltage requirements, enabling faster computation and substantial power savings. As AI applications continue to scale, cryogenic electronics provide a route to relieve the growing energy bottleneck. Additionally, depending on the setting, aerospace electronics may require reliable operation under extremely cold environments [29,30]. These diverse applications highlight the importance of developing a basis for reliable yet scalable cryogenic memories.

In this study, we propose a ferroelectric device structure compatible with cryogenic operation by systematically investigating the temperature-dependent performance of HZO ferroelectric capacitors, which represent the most fundamental ferroelectric device architecture. We examine asymmetric Pt/HZO/TiN and symmetric Pt/HZO/Pt electrode configurations to uncover electrode-dependent degradation mechanisms that become prominent specifically at cryogenic temperatures. These degradation effects are linked to interfacial chemistry, particularly the formation of TiN-induced oxynitride layers, which cause anomalous coercive voltage shifts and the eventual collapse of polarization-voltage (P-V) hysteresis loops. Our findings suggest that when designing cryogenic memories, it is necessary to consider such temperature dependent characteristics of the ferroelectric layer stack that would not be evident under normal operating conditions at room temperature.

# 2. Experimental Methods

Planar metal–ferroelectric–metal (MFM) capacitors were fabricated using two types of bottom electrodes: TiN and Pt. For the TiN bottom electrode, a 20 nm TiN layer was deposited by hollow-cathode plasma enhanced atomic layer deposition at 300 °C using $TiCl_4$ and $NH_3$ precursors. For the Pt bottom electrode, a 20 nm Ti adhesion layer and a 30 nm Pt layer were sequentially deposited on a Si wafer via sputtering. Ferroelectric HZO thin films with a thickness of 10 nm were formed by thermal ALD at 300 °C using $CpHf(NMe_2)_3$ and $CpZr(NMe_2)_3$ metal precursors with ozone as the oxidant. Top Pt electrodes were patterned and deposited by sputtering through a shadow mask to define dot structures. Post-deposition annealing was carried out by rapid thermal annealing at 500 °C for 1 min under an argon atmosphere.

Electrical characterization, including polarization–voltage (P–V) measurements, was performed using an arbitrary function generator (AFG 2021, Tektronix) and oscilloscope (MSO44B, Tektronix). Cryogenic measurements were conducted in a vacuum chamber probe station (M5VC, MS Tech, Korea) cooled by liquid nitrogen. Temperature-dependent electrical measurements were conducted by sweeping both TiN and Pt bottom electrode capacitors from room temperature down to cryogenic conditions. Cooling was achieved with liquid nitrogen, and the probe station’s hot chuck was heated to maintain stable and precise temperatures at each measurement point. After reaching the target temperature, sufficient time was allowed for thermal stabilization before taking measurements. To mitigate imprint effects, approximately 100 wake-up cycles were applied to the devices prior to data acquisition. The I-V profiles were then measured using PUND pulses with prepoling, and the switching polarization characteristics were obtained by integrating the current.

Grazing incidence X-ray diffraction (GIXRD) measurements were performed using an Empyrean diffractometer (Malvern Panalytical, Netherlands). X-ray photoelectron spectroscopy (XPS) measurements were conducted using a PHI 5000 VersaProbe (Ulvac-PHI, Japan) with a base pressure of $2.0 \times 10^{-7}$ Pa and a dual neutralizer (Ar ion and electrons). Charging correction was not applied. Instrument broadening was characterized with reference to the full width at half maximum (FWHM) of Au 4f (1.05 eV). Measurements utilized a monochromated Al Kα source (1486.6 eV; 24.5 W, 15 kV anode). The incident angle was set to 45° relative to the sample surface normal. The beam spot size was 100 μm × 100 μm, with a detection limit of 0.5 at%. Wide-scan and narrow-scan pass energies were set at 187.85 eV and 58.70 eV, respectively.

# 3. Results and Discussions

## *3.1. Ferroelectric Characteristics at Room Temperature*

Figure 1(a) schematically presents the device architectures and fabrication sequence utilized in this study. The Pt/HZO/TiN capacitor—using TiN as the bottom electrode, which is widely adopted in $HfO_2$-based ferroelectric devices due to its compatibility with CMOS processing and promotion of the orthorhombic phase—was fabricated along with a symmetric Pt/HZO/Pt structure for the comparison of cryogenic characteristics. Details of the fabrication process are provided in the Experimental Methods section.

The basic electrical characteristics of the fabricated devices were first evaluated at room temperature, as shown in Fig. 1(b). Polarization switching was evaluated using the Positive-Up Negative-Down (PUND) method with pre-poling pulses, enabling accurate extraction of the switching polarization (P). Both TiN and Pt bottom electrode devices exhibited clear and stable switching behavior, with robust P–V curves and well-defined switching current peaks, confirming ferroelectric functionality. The TiN bottom electrode (TiN BE) sample exhibited a remanent polarization ($2P_r$) value of 21.8 $\mu C/cm^2$, whereas the Pt bottom electrode (Pt BE) sample showed a slightly lower value of 19.4 $\mu C/cm^2$. This indicates that the TiN bottom electrode provides a slightly higher polarization performance, consistent with previous reports comparing the influence of bottom electrode material on ferroelectric phase formation [31,32].

In the TiN BE device, the negative-side current peak appears at a smaller absolute voltage compared to the positive-side peak, whereas in the Pt BE device the two peaks are nearly symmetric. This asymmetry originates from the internal bias induced by the work function difference between bottom TiN electrode (4.75 eV) and top Pt electrode (5.65 eV) [33], which generates a built-in electric field ($E_{int}$) expressed as:

$$E_{int} = \frac{1}{t \cdot q} \left(\Phi_{TE} - \Phi_{BE}\right)$$

where $t$ is the ferroelectric film thickness, $q$ is the elementary charge, and $\Phi$ denotes the work function. The built-in field opposes polarization switching in the negative direction, requiring a larger external field for reversal on the positive side and resulting in the observed asymmetric current-voltage (I–V) characteristics.

To verify the formation of the ferroelectric orthorhombic phase (o-phase) after annealing, GIXRD measurements were conducted as shown in Fig. 1(c). In both TiN BE and Pt BE samples, the o-phase peak was dominant. As commonly reported, the TiN bottom electrode promotes the formation of the ferroelectric o-phase, resulting in sharper diffraction peaks [34]. These results reassert why TiN is the most popular bottom electrode choice for HZO-based ferroelectric devices that operate under ambient conditions.

## *3.2. Device Degradation at Cryogenic Temperatures*

At cryogenic temperatures, the TiN BE devices exhibited limitations in ferroelectric switching, with a dramatic degradation observed at -175 ℃ as shown in Fig. 2(a). This degradation in the TiN samples is further elucidated by the temperature dependent I–V measurements presented in Fig. 2(b). Because the polarization is derived by integrating the measured current, any anomalies in the I–V loops are directly reflected in the P–V response. To provide a more comprehensive view, detailed I–V switching profiles measured from -25 °C to -175 °C in 25 °C increments are also provided in Fig. S1 of the Supplementary Information.

Comparing the I-V curves of the TiN BE sample at different temperatures, it becomes evident that the switching current peak exhibits abnormal behavior under negative bias as the temperature decreases. Specifically, we see a breakdown of the typical ferroelectric I–V profile, most notably with an asymmetric shift of the coercive voltage ($V_c$). This shift is what ultimately resulted in the collapse of the P–V hysteresis loop shown in Fig. 2(a).

The observed asymmetry in the TiN BE devices is likely attributed to the inherent asymmetric structure, where a Pt top electrode is paired with a TiN bottom electrode. The presented data were obtained with the PUND signal applied from the top electrode (TE) side. When the biasing direction was reversed (applied from BE to TE), the coercive voltage shift appeared under positive bias instead (data not shown). This directional dependence strongly suggests that the asymmetry originates from the electrode configuration.

To verify that the abnormal ferroelectric switching behavior originates from the asymmetric electrode structure, we also analyzed the characteristics of the Pt/HZO/Pt ferroelectric capacitor. As shown in Fig. 2(a), the Pt BE devices maintained robust hysteresis loops and stable ferroelectric switching even under cryogenic conditions. The corresponding I–V profiles in Fig. 2(b) reveal that the switching current peaks gradually weakened with decreasing temperature, which was also observed in the positive bias region of the TiN bottom electrode devices. This decrease in switching current peaks is consistent with the previous studies reporting that the $P_r$ of ferroelectric HZO tends to decrease as the temperature decreases [29, 35-38]. The minor coercive voltage shift observed in the Pt/HZO/Pt devices is attributed to cycling-induced redistribution of oxygen vacancies, which can lead to a variation in the internal bias field, as confirmed by additional measurements showing that the shift direction followed the cycling sequence rather than the temperature sweep direction (data not shown). However, despite this characteristic reduction in $P_r$, the ferroelectric hysteresis loops of the Pt bottom electrode capacitors remained stable throughout the entire cryogenic temperature range studied here.

The contrast between the TiN and Pt BE sample is more pronounced when we compare the evolution of $V_c$ with temperature, as summarized in Fig. 2(c). The Pt BE capacitors exhibited negligible $V_c$ change with decreasing temperature, while the TiN devices displayed a significant $V_c$ shift under negative bias for temperatures below –125 °C. For temperatures below –125 °C, the actual $V_c$ is likely greater than –4 V, but due to the ±4 V measurement window—set to avoid device breakdown at higher voltages—$V_c$ values exceeding this range could not be recorded and thus appear saturated at –4 V in the data. This pronounced asymmetry in coercive voltage observed under negative bias for the TiN-based capacitors suggests that the low-temperature ferroelectric performance degradation we observe here originates from electrode-dependent effects.

### *3.3. Chemical Origin of Cryogenic Instabilities*

To elucidate the nature of this unusual behavior, XPS measurements were performed at the interfaces between HZO and the bottom electrode as shown in Fig. 3(c). Both spectra were calibrated by referencing the C 1s core level to 284.6 eV and background corrected using a guided Shirley algorithm to reliably remove contributions from inelastic electron scattering and interface artifacts. The Ti 2p and Pt 4f regions were modeled as a sum of component peaks, each corresponding to a distinct chemical state (e.g., TiN, $TiO_xN_y$, $TiO_2$ for Ti 2p; $Pt^0$, $Pt^{2+}$, $Pt^{4+}$ for Pt 4f), using the Pseudo-Voigt line shape (a mixture of Gaussian and Lorentzian functions) to accurately account for instrumental and intrinsic broadening. Peak positions, FWHM values, and area ratios for each doublet were based on literature reports and reference standards [39-41].

In the case of TiN BEs, a significant portion of the Ti-related peaks appeared to originate from oxidized states, with only 56.4% assigned to metallic TiN, with $TiO_xN_y$ (25.0%) and $TiO_2$ (18.7%) making up the rest. In other words, nearly 44% of the interfacial Ti species were oxidized, indicating that the oxidized fraction is comparable to the metallic component. This considerable level of oxidation suggests that the overall interfacial chemistry may play a critical role in undermining device stability and operational reliability.

This strong oxidation can be attributed to three mechanisms: (i) direct oxidation of TiN during ALD processing in the presence of a strong oxidant (ozone), (ii) the oxygen scavenging effect of TiN, where O atoms diffuse from the HZO layer into the electrode, thereby oxidizing the TiN surface and leaving behind an oxygen-depleted interfacial region in the oxide, and (iii) enhanced oxygen diffusion during the post-deposition annealing process, which further promotes interfacial oxidation of TiN.

Such interfacial oxidation of TiN has been widely reported in ferroelectric $HfO_2$-based systems [16, 42-45], where oxygen scavenging leads to the formation of $TiO_xN_y$ interlayers. However, under room temperature conditions, the presence of these interlayers typically has a minimal effect on device operation and thus has not traditionally been considered a critical concern.

In contrast, the Pt bottom electrodes exhibited negligible interfacial oxidation despite undergoing identical deposition and annealing processes. The XPS profile showed that 85.4% of the Pt-related peaks corresponded to metallic $Pt^0$, while only minor fractions were observed for $Pt^{2+}$ (14.6%). In other words, the oxidized fraction of Pt was below 15%, which is less than half of that observed for TiN. This limited degree of oxidation highlights the robust chemical stability of Pt, consistent with the inert nature of noble metals. These results show that the formation of oxynitride/oxide interlayers is substantial for TiN, whereas Pt shows negligible oxidation, ensuring superior interfacial stability.

Consistent with our XPS analysis, cross-sectional HRTEM images clearly distinguish the interfacial characteristics of the two systems (Supplementary Information, Fig. S2): while Pt interface remains remarkably clean and abrupt, the TiN interface exhibits a noticeably modified and degraded. This observation aligns with previous studies on Hf-based MIM capacitors using oxidation-susceptible electrodes, where interfacial layers are frequently reported to induce performance variations [46, 47]

### *3.4. Carrier Freeze Out at the Interface*

Based on these results, the interfacial $TiO_xN_y$ layer formed at the HZO/TiN interface is likely responsible for the anomalous cryogenic behavior observed in our TiN BE samples. $TiO_xN_y$ has been reported to be an n-type semiconductor [48,49]. While such semiconductors can maintain finite conductivity at room temperature, they often undergo carrier freeze out at cryogenic temperatures, resulting in a severe reduction in conductivity. Hence, depending on its stoichiometry, the interfacial $TiO_xN_y$ is therefore susceptible to such cryogenic carrier freeze-out phenomena.

To validate this hypothesis, we additionally employed the transmission line method (TLM) to examine the temperature-dependent sheet resistance ($R_s$) of the electrodes used in this study under both oxidized and pristine conditions. Oxidation was induced by subjecting Pt or TiN electrode-only samples to the identical conditions used in the device fabrication process, consisting of the ALD sequence at 300 °C in an ozone ambient without precursors, followed by rapid thermal annealing at 500 °C. In the TLM method, the total resistance ($R_{total}$) between two metal contacts spaced at various distance L is measured, and the data are plotted as $R_{total}$ versus L. The slope of the linear fit yields the sheet resistance according to the relation [50,51]:

$$R_{total} = 2R_c + R_s \times (L/W)$$

where W is the contact pad width and $R_c$ is the contact resistance originating from the metal-semiconductor interfaces. For these measurements, aluminum was deposited for the TLM pads. The TLM pads were designed with a width of 300 µm and spacings (L) of 10-200 µm.

As shown in Fig. 4, pristine TiN electrodes displayed metallic conductivity at both room temperature and cryogenic temperature, with negligible change in $R_s$. In contrast, oxidized TiN electrodes exhibited a dramatic increase in sheet resistance under cryogenic conditions, reaching the hundred giga ohm ($10^{11}$ Ω/sq) range, indicating a transition to an insulating state. These oxidized TiN samples maintained ohmic behavior with mA currents at room temperature, but their current levels dropped sharply to the pA range at cryogenic temperatures, reflecting orders-of-magnitude increases in resistance due to carrier freeze out. On the other hand, both pristine and oxidized Pt electrodes remained highly conductive across all temperatures, with their $R_s$ values showing minimal variation and supporting stable charge transport.

To interpret the large $R_s$ increase observed only for oxidized TiN, we model the $TiO_xN_y$ interlayer as a nondegenerate semiconductor. We assume (i) $E_c - E_f \gg kT$ (nondegenerate limit), (ii) a constant density of states $D(E) \approx D_o$, and (iii) lattice-limited mobility $\mu(T) \propto T^{-3/2}$, where $E_c$ is the conduction band edge, $E_f$ is the Fermi level, and $k$ is the Boltzmann constant. Then $n(T) = D_o \, \mathrm{kT} \exp(-\frac{E_c - E_f}{kT})$, and the resistance ratio between 298 K and 98 K becomes

$$\frac{R_2}{R_1} = \left(\frac{T_1}{T_2}\right)^{-\frac{1}{2}} \exp(\left[-(E_c - E_f)\left(\frac{1}{kT_1} - \frac{1}{kT_2}\right)\right]).$$

Since $TiO_xN_y$ exhibits n-type semiconducting behavior primarily due to electron donation from oxygen vacancies, $E_f$ can be reasonably approximated by the defect level associated with these vacancies [52]. With nitridation the valence band maximum shifts while the Ti 3d-derived conduction band minimum and vacancy level remain nearly fixed, so $E_c - E_f < 0.7\ eV$ is expected [53]. By substituting the experimentally obtained resistance ratio $(R_2/R_1 = 8.2 \times 10^9)$ into the above relation, we estimate $E_c - E_f \approx 0.294\ eV$ which is consistent with carrier freeze out in the $TiO_xN_y$ layer and the cryogenic rise in $R_s$.

### *3.5. Electric Field Redistribution at Cryogenic Temperatures*

Based on this information, the $TiO_xN_y$ interlayer formed at the HZO/TiN interface in our TiN BE ferroelectric capacitors likely becomes insulating under cryogenic conditions because the free electron density is drastically decreased. This insulating interlayer can affect the sample in different ways according to bias direction.

Figure 5 illustrates the behavior of our TiN BE device at cryogenic temperatures under different bias conditions. When a positive bias is applied to the top electrode—corresponding to a negative bias on the TiN side—electrons are readily injected from the TiN electrode into the $TiO_xN_y$ interlayer. This fluent electron injection prevents strong depletion, allowing most of the applied voltage to drop across the ferroelectric HZO layer and enabling normal polarization switching.

In contrast, when the bias polarity is reversed (negative bias at the top electrode, positive bias at the TiN side), electrons are extracted from the $TiO_xN_y$ interlayer. Given the already low carrier density at cryogenic temperatures, this leads to deep depletion within the interlayer. The resulting depletion capacitance consumes part of the applied voltage, effectively reducing the voltage drop across the HZO film. This redistribution of the electric field diminishes the effective driving force for polarization reversal in the HZO, which would result in a shift in $V_c$.

To quantitatively test our hypothesis, we estimated the voltage dropped across $TiO_xN_y$ from the $V_c$ shift and used it to extract the interfacial thickness from capacitance. In Fig. 2(c), the $V_c$ shifts from −0.94 V (RT) to −2.8 V at -100 ℃, yielding an additional drop of $|\Delta V_c| \approx 1.86$V. Assuming that the intrinsic coercive field of HZO does not change significantly, we attribute this $|\Delta V_c|$ to the series drop across the insulating $TiO_xN_y$ layer.

For two series capacitors, charge continuity gives $C_{\mathrm{HZO}}|V_{\mathrm{HZO}}| = C_{\mathrm{TiO_xN_y}}|V_{\mathrm{TiO_xN_y}}|$, where $C_{\mathrm{HZO}}$ ($V_{\mathrm{HZO}}$) and $C_{\mathrm{TiO_xN_y}}$ ($V_{\mathrm{TiO_xN_y}}$) are the capacitance (voltage drop) values associated with the HZO and $TiO_xN_y$ layers, respectively. Hence, $C_{\mathrm{TiO_xN_y}}/C_{\mathrm{HZO}} = |V_{\mathrm{HZO}}|/|V_{\mathrm{TiO_xN_y}}| \approx 0.94/1.86 \approx 0.51$. With the measured total capacitance $C_{\mathrm{tot}} = 0.48$ nF at 100 kHz, the capacitance of $TiO_xN_y$ layer can be calculated as

$$C_{\mathrm{TiO_xN_y}} = (\frac{C_{HZO}C_{TiO_xN_y}}{C_{\mathrm{HZO}}}) / (\frac{C_{\mathrm{HZO}} + C_{\mathrm{TiO_xN_y}}}{C_{\mathrm{HZO}}}) = \left(1 + \frac{V_{\mathrm{HZO}}}{V_{\mathrm{TiO_xN_y}}}\right) C_{\mathrm{tot}} \approx 1.51 \times 0.48 \approx 0.72\ nF.$$

Using $C = \varepsilon_0 \varepsilon_{TiO_xN_y} A/d_{TiO_xN_y}$ with the vacuum permittivity $\varepsilon_0 = 8.85 \times 10^{-12} F/m$ and the device area $A = 3.9 \times 10^{-8}\ \mathrm{m}^2$, the thickness of the $TiO_xN_y$ layer $d_{\mathrm{TiO_xN_y}}$ can be expressed as

$$d_{\mathrm{TiO_xN_y}} = \varepsilon_0 \varepsilon_{\mathrm{TiO_xN_y}} A/C_{\mathrm{TiO_xN_y}} \approx 0.478\, \varepsilon_{\mathrm{TiO_xN_y}}\ \mathrm{nm}.$$

Taking the dieletric constant of $TiO_xN_y$ to be $\varepsilon_{\mathrm{TiO_xN_y}} \approx 5$ at 100 kHz [54-56], we obtain $d_{\mathrm{TiO_xN_y}} \approx 2.4$ nm which aligns well with previous reports of $TiO_xN_y$ interlayers typically ranging from a few nanometers to ~10 nm in similar structure devices [57-59]. This consistency in order of magnitude confirms that the extracted thickness of $TiO_xN_y$ layer in our devices is physically reasonable and representative of interfacial oxidation commonly observed at TiN bottom-electrode interfaces in HZO ferroelectrics.

### *3.6. Collective Model of Device Failure and Guidelines for Cryostable Ferroelectrics*

Collectively using the information we have acquired up to this point, it is possible to come up with a comprehensive model that explains our low-temperature ferroelectric capacitor data. First, we consider the TiN BE sample. During fabrication, the TiN interface is exposed to oxidizing conditions—atomic-layer deposition with ozone, oxygen scavenging by TiN, and post-annealing—all of which promote the formation of a $TiO_xN_y$ interlayer. This $TiO_xN_y$ layer is not fully metallic but behaves as a semiconductor whose carriers freeze out at cryogenic temperatures, leading to a drastic drop in conductivity. If the temperature is further reduced to deep-cryogenic levels typically used in quantum applications, the carrier concentration will decrease even more significantly, thereby intensifying the freeze-out effect and further lowering conductivity, exacerbating this issue. Under bias directions that extract electrons from the $TiO_xN_y$, deep depletion occurs and this insulating layer consumes most of the applied voltage, leading to a significantly reduced field across the HZO film. This causes the coercive voltage to shift to larger values as the temperature decreases, and eventually, as the effective electric field in HZO falls below the threshold for full polarization reversal, the P-V hysteresis loop collapses.

In contrast, Pt BE devices exhibit negligible interfacial oxidation under identical processing conditions. In the absence of a semiconducting depletion layer, the entire applied voltage continues to drop across the ferroelectric HZO layer even at low temperatures, maintaining the necessary field for polarization switching. Consequently, Pt-based capacitors preserve clear and stable P–V hysteresis loops even at –175 °C, whereas TiN-based devices lose ferroelectric functionality under the same cryogenic conditions.

From a design standpoint, our findings highlight electrode choice and suppression of interfacial oxidation as primary levers for cryogenic-compatible HZO devices: (i) adopt chemically inert electrodes (e.g., Pt) to minimize interfacial reactions, and (ii) when TiN is used, mitigate oxidation (barrier layers, process/anneal optimization) to prevent freeze-out-induced depletion. Given the exponential nature of carrier freeze-out effect, these interfacial considerations become even more critical at deep-cryogenic temperatures (4 K and below), providing an essential 'early warning' for devices intended for quantum applications. Furthermore, because the studied stack is the foundational HZO capacitor, these stability insights extend beyond any single application and are directly relevant to HZO-based memories, negative-capacitance devices, and other integrated ferroelectric components that must operate reliably under cryogenic conditions.

# 4. Conclusion

We examined the cryogenic operation of HZO metal–ferroelectric–metal capacitors with two electrode stacks (Pt/HZO/TiN and Pt/HZO/Pt) and identified electrode-dependent degradation that emerges only at low temperature, directly impacting device stability. Under cooling, Pt/HZO/TiN devices develop a bias-direction asymmetry in the switching window, manifested as a temperature-amplified displacement of the coercive window and, ultimately, loss of the P–V hysteresis, whereas Pt/HZO/Pt devices retain stable ferroelectric switching across the same range. XPS shows that oxidized $TiO_xN_y$/$TiO_2$ species form at the HZO/TiN interface, while the HZO/Pt interfaces remain relatively unaltered. Separate TLM measurements confirm that this oxidized

TiN becomes effectively insulating at cryogenic temperatures due to carrier freeze out. These results support a scenario in which a depletion-dominated interlayer at the HZO/TiN interface diverts part of the applied voltage away from the ferroelectric film, reducing the effective drive for polarization reversal and compromising low-temperature stability. All in all, our work demonstrates that the optimized device structure for cryo-stable operation may be different from conventional, room temperature cases, implying that future investigations in this area is vital for the development of high-performance, cryo-compatible electronics.

# Acknowledgements

This work was supported by National Research Foundation of Korea (NRF) grants funded by the Ministry of Science and ICT (MSIT) (RS202400348416, RS202502214734), as well as the Basic Science Research Program through the National Research Foundation of Korea (NRF) funded by the Ministry of Education (MOE) (RS202525433845).

# Data availability

All data presented in the manuscript is available on request to the corresponding authors.

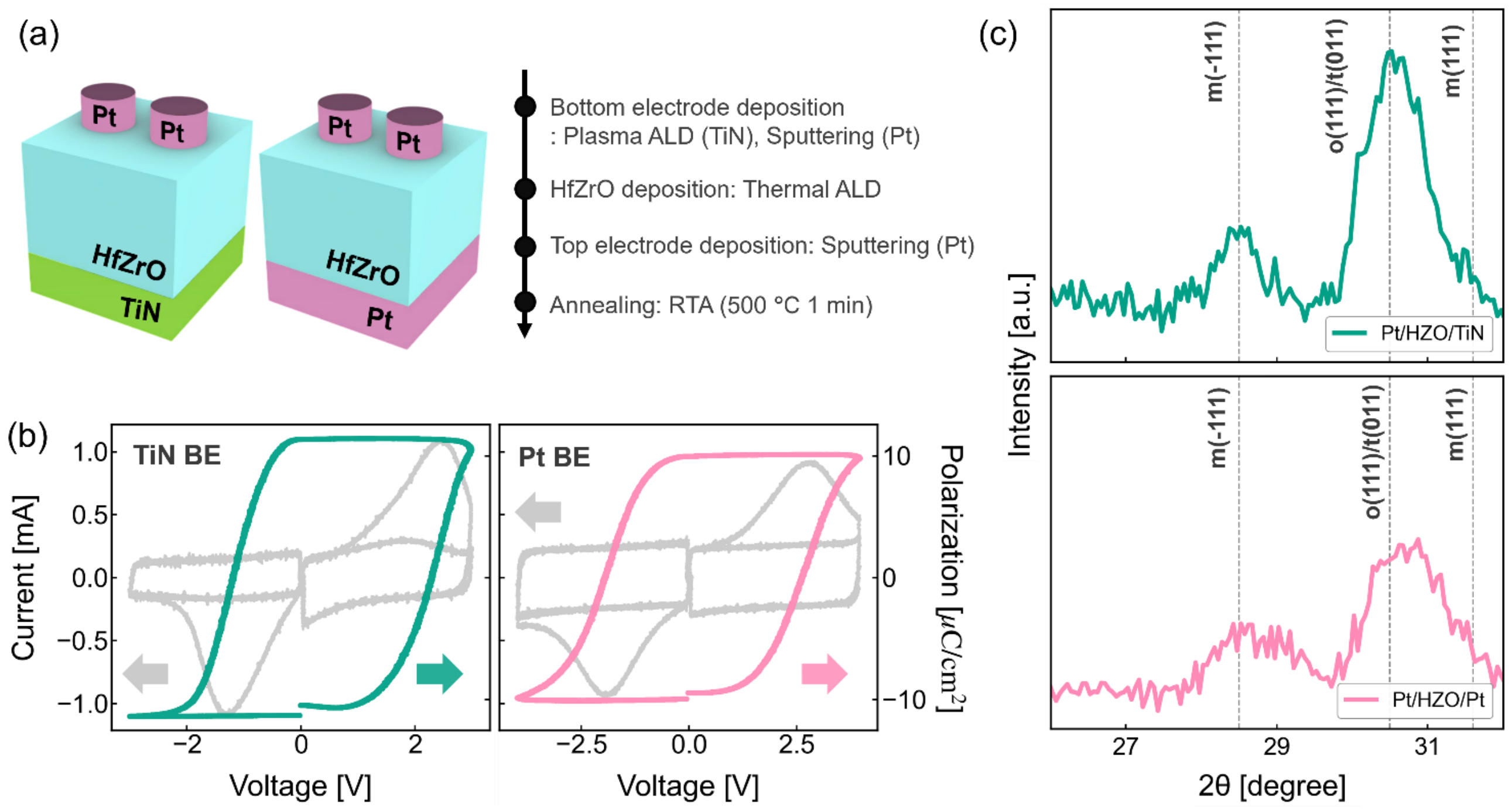

**Figure 1.**

(a) Schematic illustration of the Pt/HZO/TiN and Pt/HZO/Pt capacitor structures and fabrication sequence used in this study.

(b) Room-temperature ferroelectric characteristics measured by the PUND method, showing stable polarization switching in both devices and an internal-bias-induced asymmetry in the TiN bottom-electrode capacitor.

(c) GIXRD patterns of the two capacitors, confirming dominant o-phase formation in both devices, with slightly stronger o-phase stabilization in the TiN-based device.

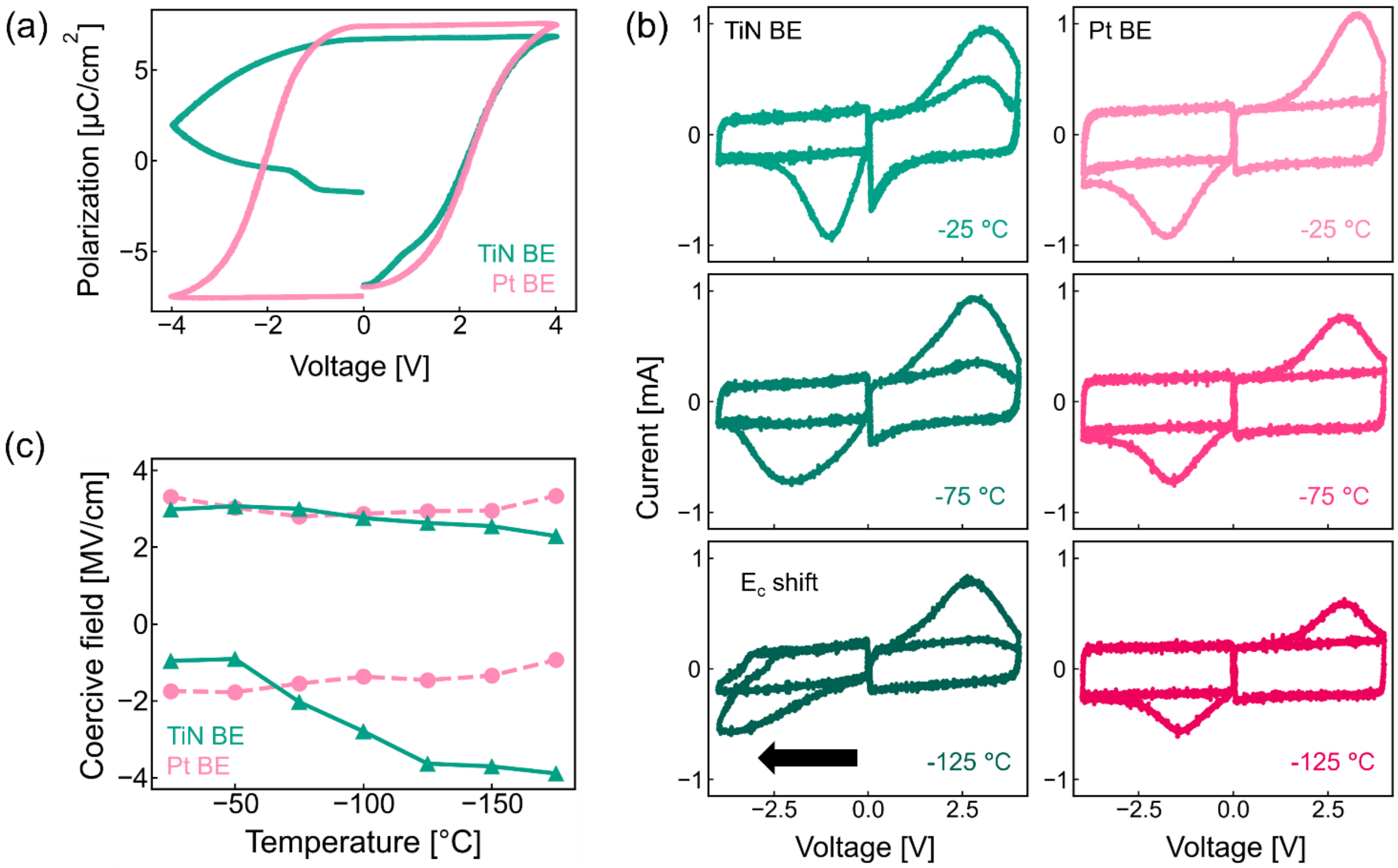

**Figure 2.**

(a) Temperature-dependent P–V hysteresis loops of Pt/HZO/TiN and Pt/HZO/Pt capacitors measured from room temperature to –175 °C. Severe degradation is observed in the TiN BE device, while the Pt BE device retains stable ferroelectric behavior.

(b) Corresponding I–V switching current profiles obtained by the PUND method, showing an asymmetric shift of coercive voltage under negative bias for the TiN BE device, whereas the Pt BE device maintains symmetric switching peaks.

(c) Evolution of coercive voltage ($V_c$) with temperature for the two devices, highlighting negligible temperature dependence for Pt BE capacitors and a pronounced negative-bias $V_c$ shift below –125 °C for TiN BE capacitors, confirming electrode-dependent degradation of cryogenic ferroelectric switching.

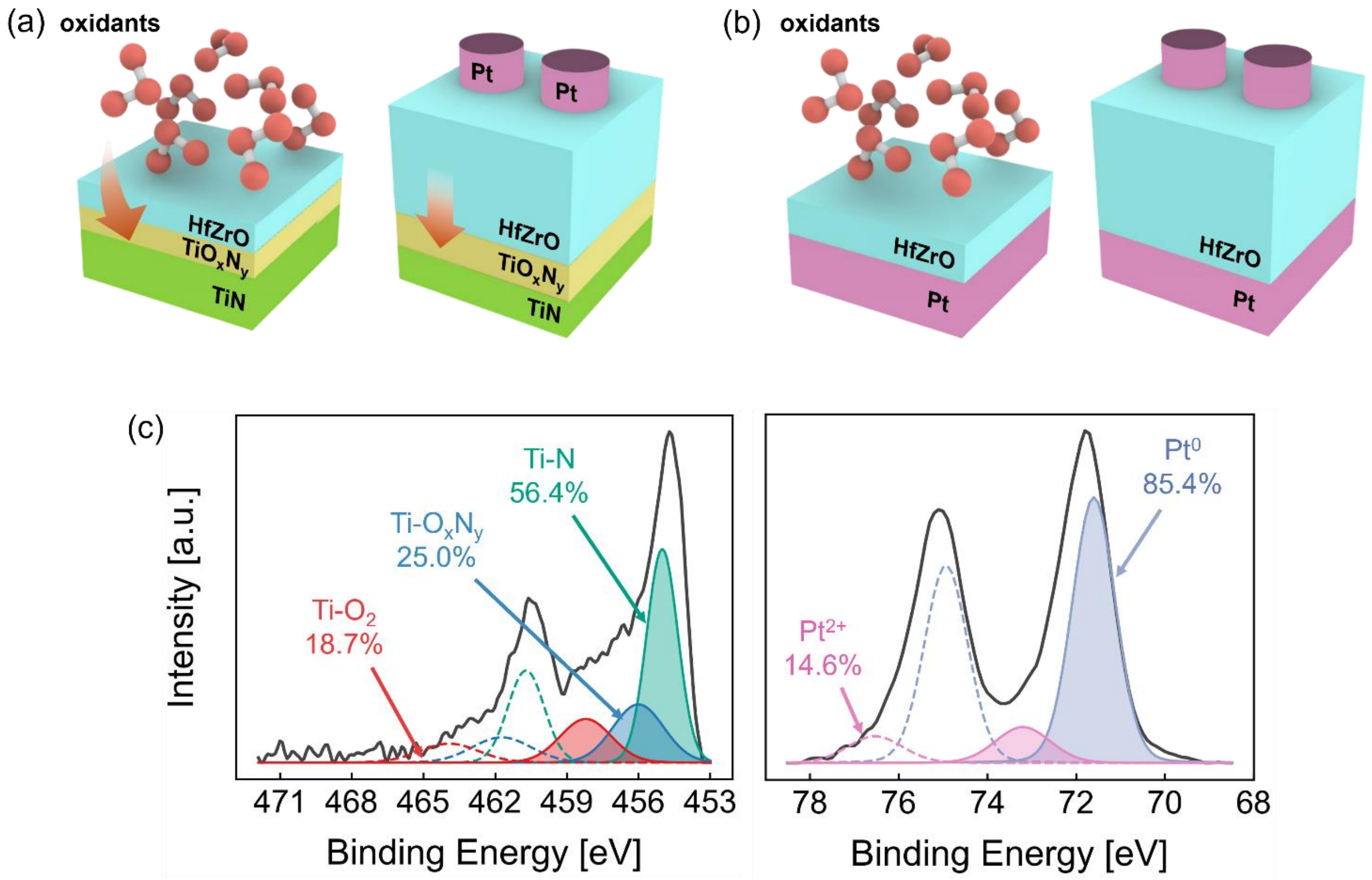

**Figure 3.**

(a) Schematic illustration of interfacial oxidation mechanisms at the TiN BE, depicting direct oxidation during ALD in the presence of ozone and the oxygen-scavenging behavior of TiN that drives oxygen diffusion from the HZO layer into the electrode.

(b) Schematic of the inert Pt BE interface, showing that the noble-metal electrode maintains a chemically stable and oxidation-free interface before and after processing.

(c) XPS spectra of the HZO/bottom electrode interfaces. $TiO_xN_y$ and $TiO_2$ species are evident at the TiN interface, while the Pt interface remains largely inert with negligible oxidation. These results highlight the strong oxidation tendency of TiN and the interfacial stability of Pt, emphasizing the crucial influence of electrode chemistry on cryogenic ferroelectric reliability.

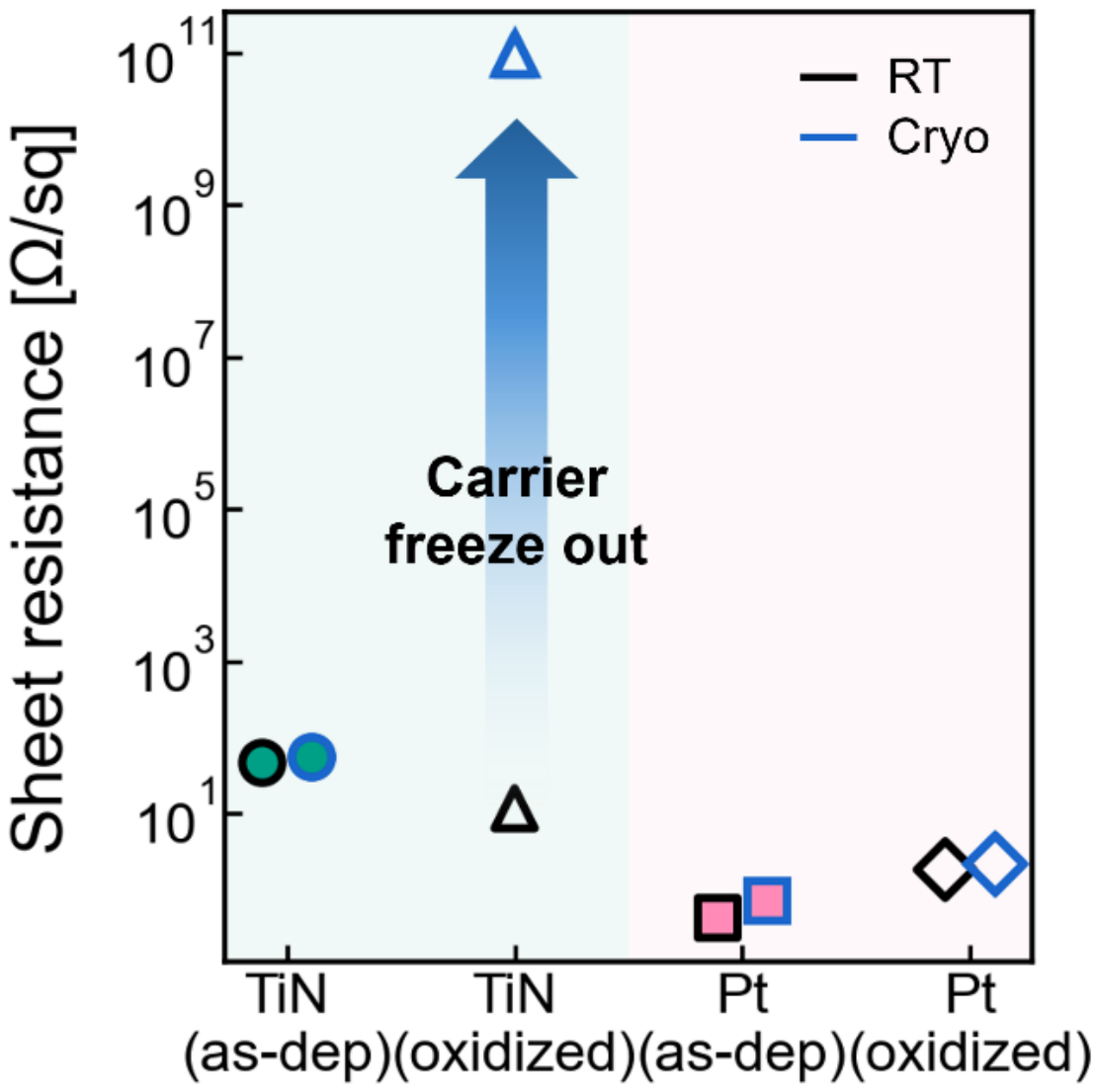

**Figure 4.**

Sheet resistance of pristine and oxidized electrodes at room and cryogenic temperatures: oxidized TiN exhibits an abrupt increase in sheet resistance under cryogenic conditions due to carrier freeze out, whereas pristine TiN and Pt remain highly conductive.

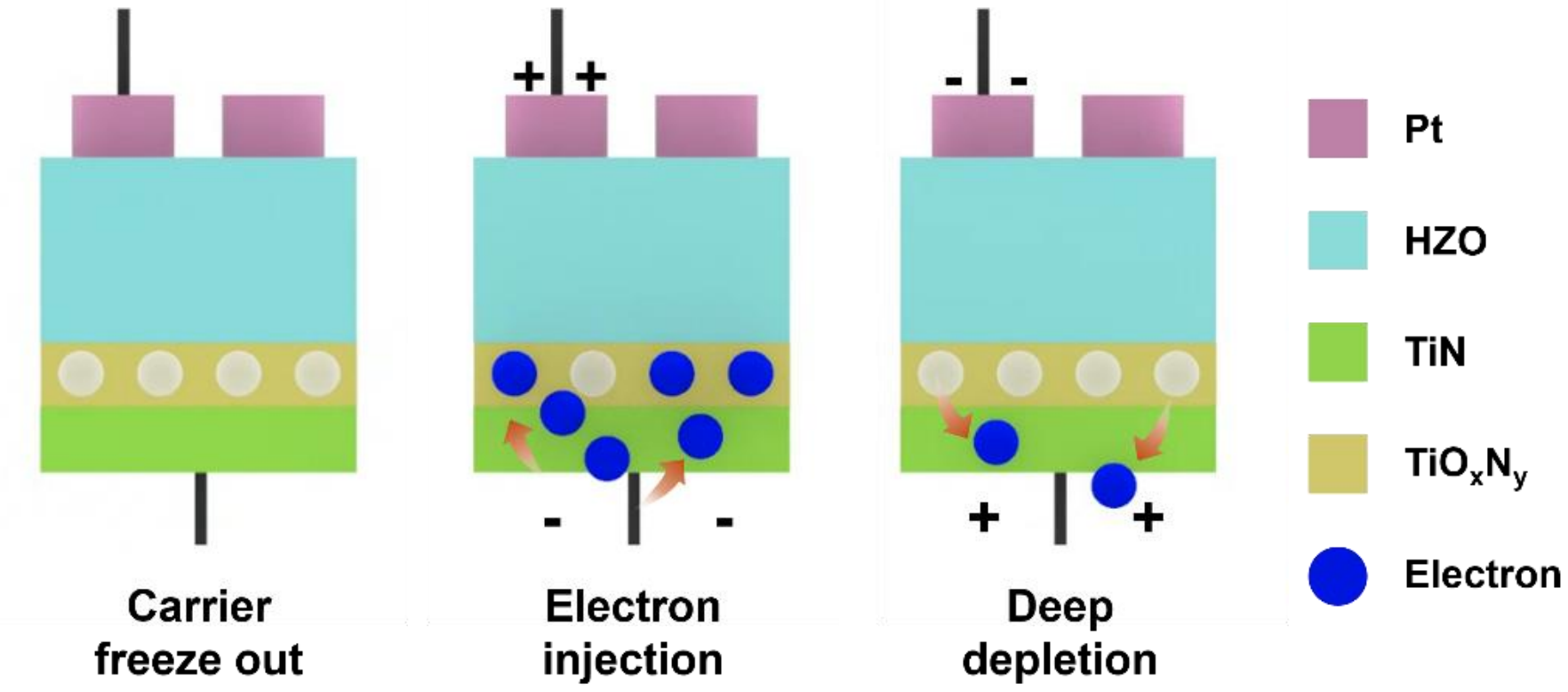

**Figure 5.**

Bias-dependent carrier injection behavior in the TiN BE device at cryogenic temperatures. Electron injection under positive bias is relatively unaltered and allows normal polarization switching, whereas reversed bias induces depletion in the $TiO_xN_y$ interlayer, reducing the effective field across HZO and leading to polarization collapse.